\documentclass[10pt]{iopart}
\usepackage[utf8]{inputenc}
\usepackage{graphicx}
\usepackage{hyperref}
\usepackage[super,square]{natbib}
\usepackage[toc,page]{appendix}
\usepackage{listings}
\usepackage{color}

\usepackage{grffile}

\definecolor{blue}{RGB}{0,0,255}
\definecolor{red}{RGB}{160,0,0}
\definecolor{green}{RGB}{0,150,0}
\definecolor{gray}{RGB}{128,128,128}

\definecolor{codegreen}{rgb}{0,0.6,0}
\definecolor{codegray}{rgb}{0.5,0.5,0.5}
\definecolor{codepurple}{rgb}{0.58,0,0.82}
\definecolor{backcolour}{rgb}{0.95,0.95,0.95}
\usepackage{float}
\usepackage{array}
\usepackage{tabularx}
\usepackage{caption}
\usepackage{subcaption}

\usepackage{iopams}

\begin{document}
\bibliographystyle{unsrt}

\title{Extending Differential Dynamic Microscopy (DDM) to the continuum}

\author{Finn Dawson, Oscar de Wit, Joseph Hansell,  and Pietro  Cicuta}

\address{Cavendish Laboratory, University of Cambridge, Cambridge CB3 0HE, U.K.}
\ead{pc245@cam.ac.uk}
\vspace{10pt}

\begin{abstract}
Differential dynamic microscopy (DDM) is a video analysis technique to obtain the intermediate scattering function (ISF) of a system. The ISF characterises the dynamics in the system. DDM is typically applied to video data, up to now limited to experiments carried out with optical microscopes.
%
%
One of the key features of DDM as a video analysis method is that it does not require image segmentation, it is largely agnostic to what is in the image, and to how the image appears. In the case of an image composed of well defined particles, it is possible to extract dynamics from identifying and tracking the particles - DDM is not required. This would also be the `knowledge' in a computer simulation of particle movements. In both cases the positions would be known to high precision, typically with sub-pixel localisation experimentally, and to numerical accuracy in simulations.   We develop here some techniques for data analysis that build on  the DDM concept of analysing the signal in `difference images', applying this to the case of numerical simulations  of a simple model of persistent motions and flocking,  demonstrating a rapid data analysis to determine the mean square displacement.   This is useful in two ways. Firstly, simulating a system and seeing what is recovered by DDM can be an essential validation of applying DDM to experimental data. Secondly, the tools presented here (developing DDM to the continuum situation) are a stepping stone to extending DDM to the study of spatio temporal coherence, and measuring flock sizes, which is presented as a companion paper.
%
\end{abstract}

%
%
%
%
%


\ioptwocol

\section{Introduction}
\label{sec:Introduction}

Differential dynamic microscopy (DDM) is a video analysis technique developed in 2008 by Cerbino and Trappe~\cite{OriginalDDM} originally to characterize motion in colloidal suspensions. It extracts properties from a sequence of images (a video) essentially without user input or image analysis. It has since then been applied to a variety of samples measured  via optical microscopy videos, and has become a modern alternative to dynamic light scattering (DLS) experiments~\cite{ddmReview}.  The power of the technique lies in its experimental simplicity compared to scattering approaches, as well as also in the complete lack of any image preprocessing or feature segmentation on the frames. The original DDM was intended as a code to characterize uniform, directionally isotropic samples, with a single underling dynamics.  Under these assumptions it was already powerful,  distinguishing  Brownian from directed motions and returning respectively the diffusion coefficient or the translation velocity, respectively.    These assumptions  have since been overcome, e.g. in~\cite{poon12} it was possible to distinguish fractions of motile and non-motile bacteria.  Other important developments have come from extending the domain of application to more general dynamics, e.g. subdiffusive motions that are characteristic of both viscoelastic liquids and gels~\cite{cerbino22}. Videos need not be from bright-field microscopy, DDM is also effective for videos recorded through a range of other imaging methods, including dark-field microscopy~\cite{DarkField}, polarized microscopy~\cite{Polarized} and light-sheet microscopy\cite{lightSheetMicroscopy}.  A variety of soft matter systems have been studied with DDM, including liquid crystals~\cite{LiquidCrystals}, bacteria~\cite{poon12,Bacteria} and proteins~\cite{Proteins}. This breadth of research was highlighted in~\cite{ddmReview}, along with a summary of some of the more recent and promising advances in the field. This review also covers the strengths, weaknesses and history of DDM in more detail than is possible to include in this paper. It should be noted that since 2017 over $60$ additional papers have cited the original publication of DDM, including one detailing a new technique that utilises the colour data of specially illuminated samples in order to detect dynamics taking place faster than the frame rate of the camera~\cite{twoColourDDM}.
As shown in~\cite{poon12,wilson2011differential,ferri2011kinetics}, DDM can be used at different times to characterise  non--ergodic processes.

The work is structured in two parts: First, we set out a simple ``forward simulation'' environment to create ``in-silico'' motility and flock data, and find a set of particle dynamics and interactions such that emergent complex behaviour, comparable to flocking birds or schooling fish, is obtained. This is a simple model with low number of free input parameters. Second, we show the outcome of `simple' DDM.  There is a novel aspect here, of using DDM from the output of a simulation (i.e. when particle trajectories are known). Whilst this is not in itself useful experimentally (if one has trajectories, many other forms of analysis will yield the metrics of interest), it will be useful in validating to what extent DDM  algorithms can extract dynamical information from the outputs of computational simulations, showing where one can  recover the free input parameters of the simulations. In the companion paper~\cite{flock_multi_multi} we show an extension of the methods developed here for a complete analysis of flocking.

\begin{figure}[t!]
\centering
\includegraphics[width=0.9\linewidth]{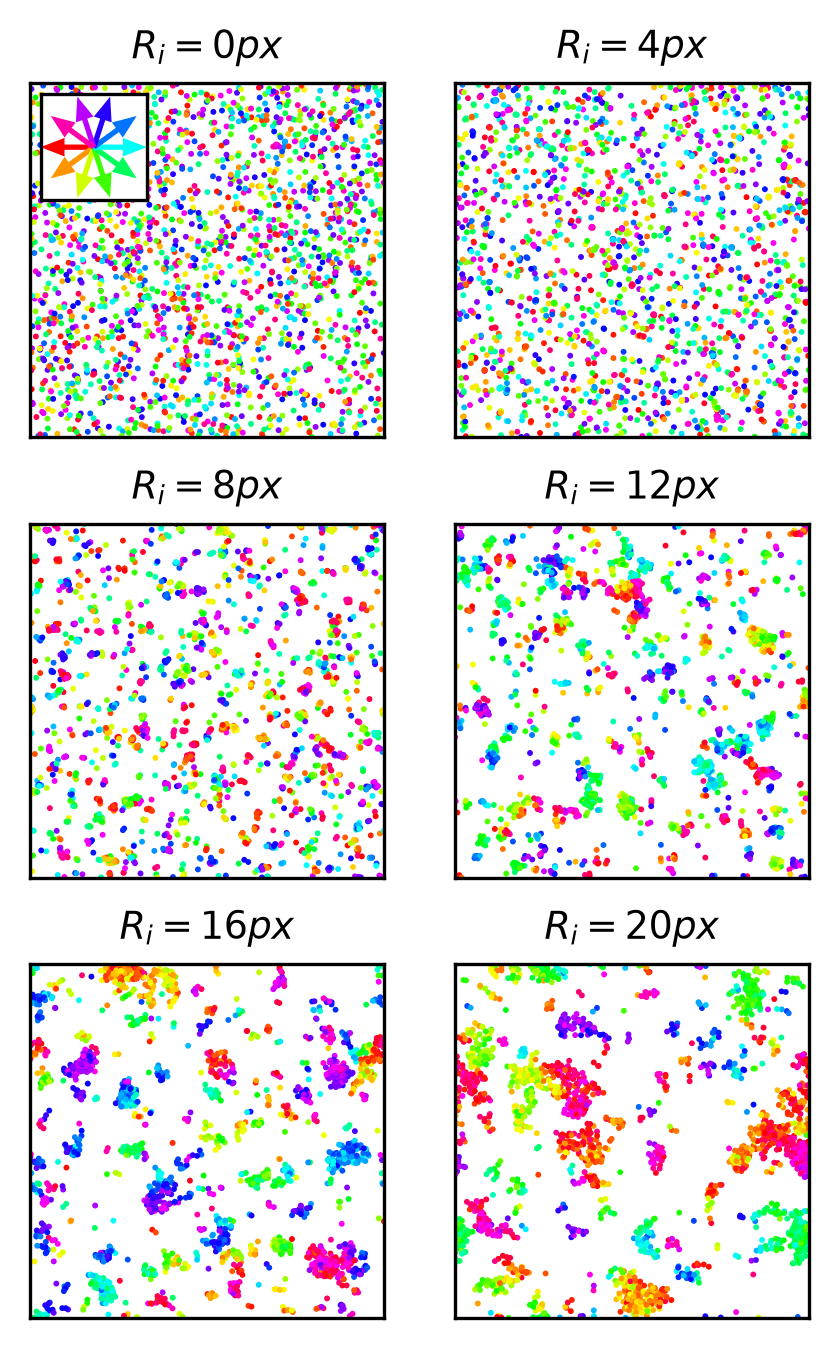}
\caption{The system studied here, as an example of using DDM to recover complex dynamics, is the persistent motion of particles, interacting via their velocities. This is a series at constant density; as the radius of influence of the particles increases, they form continually larger flocks, as has previously been observed for Vicsek style models~\cite{similarFlocks}. Each dot in the figures represents a single particle, and their directions of travel are represented by their colour. Each snapshot here represents  the state of a  simulation after $1,050$ `frames'. $R_i$ has units of $\mathrm{px}$. Videos corresponding to all these conditions are available on \href{https://github.com/Finn-Dawson/continuum_ddm_and_flock_multimulti.git}{github}.}
\label{fig:snapshotGroup}
\end{figure}

\section{Background}
\label{sec:Theory}

\subsection{The DDM algorithm in the context of simulations}
\label{sub:DDMTheory}

For any set of moving, point-like particles, the particle density may be defined as
\begin{equation}
\label{equ:ParticleDensity}
\rho\left(\boldsymbol{x},t\right)=\sum_i{\delta\left(\boldsymbol{x}-\boldsymbol{x}_i\left(t\right)\right)},
\end{equation}
where $\boldsymbol{x}_i\left(t\right)$ are the positions of the particles at time $t$. This is a generalised function, its validity as a density is demonstrated by the fact that its integral over a space is equal to the number of particles within that space.

The aim of the DDM algorithm is to calculate the image structure function,  originally introduced in the DLS literature, defined as\cite{ScatteringFunctions}
\begin{equation}
\label{equ:ISF}
D\left(\boldsymbol{q},\tau\right)=\left\langle\left|\tilde{\rho}\left(\boldsymbol{q},t+\tau\right)-\tilde{\rho}\left(\boldsymbol{q},t\right)\right|^2\right\rangle_t,
\end{equation}
%
%
where $\boldsymbol{q}$ is a wave vector, $\tau$ is a time delay, the angle brackets indicate a time average, and the overtilde denotes that a Fourier transform has been performed on the particle density.     An important thing to note about the above equations is that the functions involved are naturally  continuous in space and time. However in experiments the input of the DDM algorithm is typically a video, which is composed of a set of pixel brightnesses for a discrete set of positions, and frames at discrete times. In this case  $\rho\left(\boldsymbol{x},t\right)$ is the video data, where $\boldsymbol{x}$ is discrete and represents the pixel position, and $t$ is a frame number.
%
In the usual image-based processing, the  Fourier transform is a two-dimensional and discrete image transform. This additionally restricts $\boldsymbol{q}$ to a finite and discrete set of wave vectors corresponding to the discrete spatial frequencies  of the image transform output, and $\tau$ is limited to be an integer (number of frames in frame intervals). In typical DDM, the time average in Eq.~\ref{equ:ISF} is over the whole dataset in the case of stationary processes; this is one of the aspects explored in the companion paper~\cite{flock_multi_multi}.

It has been shown that the image structure function may be written as\cite{OriginalDDM}
\begin{equation}
\label{equ:StructuretoScatter}
D\left(\boldsymbol{q},\tau\right)=A\left(\boldsymbol{q}\right)\left[1-f\left(\boldsymbol{q},\tau\right)\right]+B\left(\boldsymbol{q}\right),
\end{equation}
where $f\left(\boldsymbol{q},\tau\right)$ is another common function in the DLS literature, known as the normalised intermediate scattering function, and $A\left(\boldsymbol{q}\right)$ and $B\left(\boldsymbol{q}\right)$ are typically treated as fitting parameters in experiments. It has been shown that $B\left(\boldsymbol{q}\right)$ is equal to two times the power spectrum of the camera noise~\cite{BNoise}, so   for computational simulations we expect this to be zero. Additionally, if the number of particles is a constant, Parseval's theorem fixes $A\left(\boldsymbol{q}\right)$ as twice the total number of particles. So for the case of a computational simulation with a fixed number of particles, $N_p$, the image structure function is given by
\begin{equation}
\label{equ:4}
D\left(\boldsymbol{q},\tau\right)=2N_p\left[1-f\left(\boldsymbol{q},\tau\right)\right].
\end{equation}
The intermediate scattering function can therefore be obtained directly from the output of the DDM algorithm, without any fitting required in this case.

In order to progress further in interpreting the DDM output, an explicit form of the intermediate scattering function is required.
%
%
The radial average of the intermediate scattering function can be  used when the dynamics is directionally isotropic, then $q=|\boldsymbol{q}|$.
A general form can be used to characterise dynamics  with respect to $\tau$, the exponential given by\cite{msdFitBook}
\begin{equation}
\label{equ:EmpiricalFit}
f\left(q,\tau\right)=e^{-\frac{\tau}{\tau_c\left(q\right)}},
\end{equation}
where $\tau_c\left(q\right)$ may be interpreted as the characteristic timescale over which structure is lost at the real-space length scale corresponding to the given wavenumber. This approach is not always mathematically rigorous but can be used empirically, and is typically used when the general dynamics of the particles are unknown.

\begin{figure}[t!]
\centering
\includegraphics[width=0.9\linewidth]{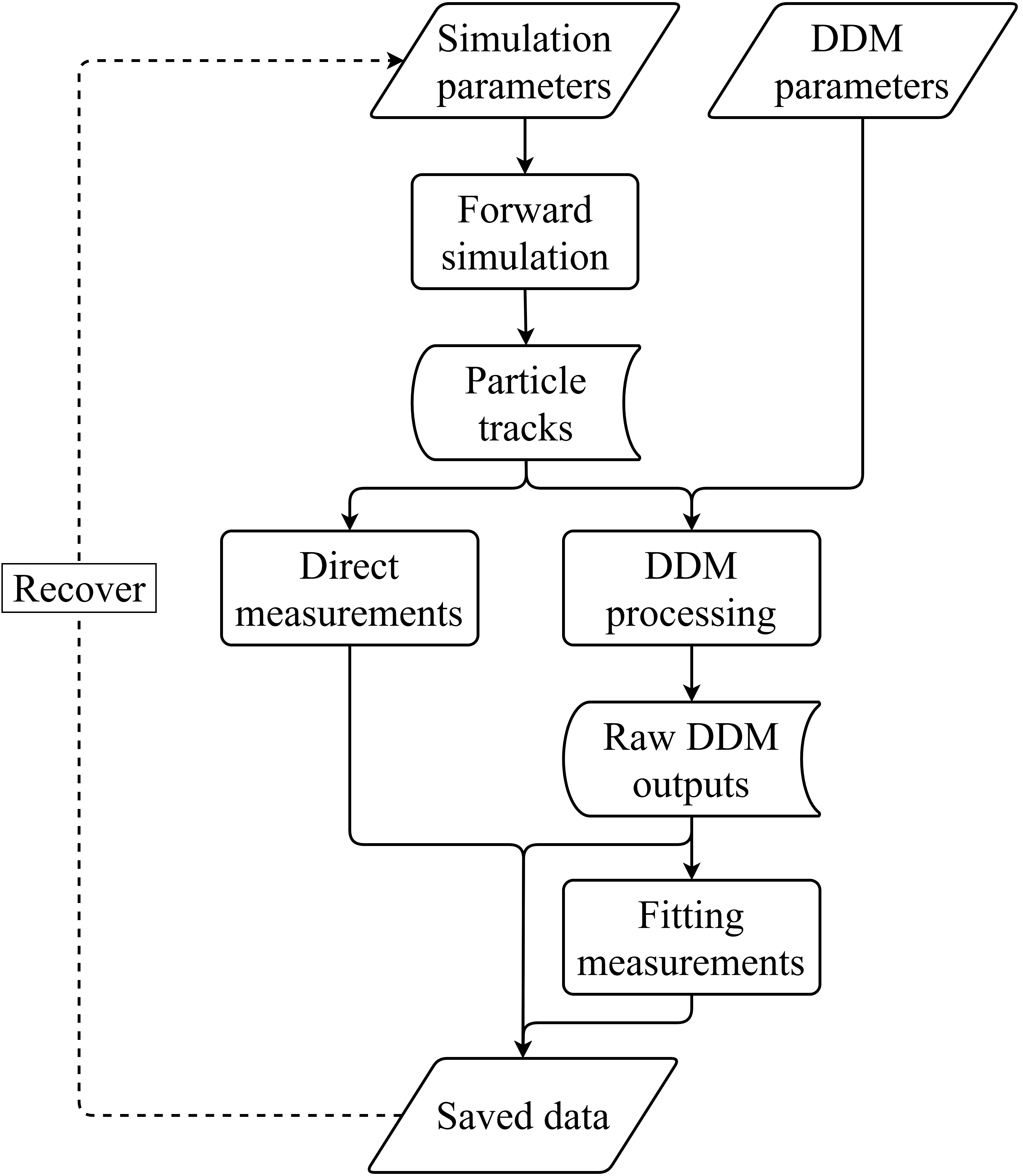}
\caption{An outline of how information flows through the code pipeline.
The dashed arrow represents the aim of the work, i.e. showing the power of DDM to recover the underlying parameters of the simulation, thus suggesting its ability to characterise this class of persistent motion and flocking dynamics.}
\label{fig:codePipeline}
\end{figure}

If, on the other hand, the distribution of particle displacements are known to be Gaussian, then the intermediate scattering function (ISF) is expected to be\cite{msdFitBook}\cite{msdFitArticle}
\begin{equation}
\label{equ:MSDfitting}
f\left(q,\tau\right)=e^{-\frac{q^2\langle\boldsymbol{x}^2(\tau)\rangle}{4}},
\end{equation}
where $\langle\boldsymbol{x}^2(\tau)\rangle$ is the mean squared displacement (MSD) of particles in time $\tau$. If the general form of $\langle\boldsymbol{x}^2(\tau)\rangle$ is known, then this can be used to fit unknown parameters such as diffusion coefficients, persistence lengths or speeds.


The following scattering functions  are relevant for cases of directionally persistent motion and flocking which we will consider here. In the case that the speeds are uniformly distributed on a sphere of radius $v_0$, then the ISF is
\begin{equation}
\label{equ:sinc}
f\left(q,\tau\right)=\mathrm{sinc}\left(q v_0 \tau\right),
\end{equation}
in the case that the speeds are uniformly distributed on a circle of radius $v_0$, then the ISF is the zeroth-order ordinary Bessel function of the first kind:
\begin{equation}
\label{equ:J0}
f\left(q,\tau\right)=\mathrm{J_0}\left(q v_0 \tau\right),
\end{equation}
and in the case that the speeds are all distributed in the direction of one velocity $\boldsymbol{v}_0$, then the ISF is
\begin{equation}
\label{equ:cos}
f\left(\boldsymbol{q},\tau\right)=\cos\left(\boldsymbol{q}\cdot \boldsymbol{v}_0 \tau\right).
\end{equation}

\subsection{Some important mean squared displacements}
\label{sub:MSDtheory}

In the absence of inter-particle interactions, there are two characteristic behaviours that are relevant to this work, which occur in a two dimensional plane.
%
%
%
In Brownian motion the distribution of particle displacements is Gaussian, and the mean squared distance is\cite{BrownianMotion}
\begin{equation}
\label{equ:8}
\langle\boldsymbol{x}^2(\tau)\rangle_{\mathrm{Brownian}}=4D\tau,
\end{equation}
where $D$ is the diffusion coefficient of the motion.

Another very interesting behaviour is that of a particle following a curved path with a constant speed, $v$, and a persistence length, $P$. The path that the particle follows is analogous to the worm-like chain from polymer physics, which has a mean squared end to end distance of\cite{wormLikeChainMSD}
\begin{equation}
\label{equ:wormLikeChainMSD}
\langle\boldsymbol{x}^2(L_w)\rangle_{\mathrm{Worm}}=2 P L_w\left[1-\frac{P}{L_w}\left(1-e^{-\frac{L_w}{P}}\right)\right],
\end{equation}
where $L_w$ is the total length of the polymer. This length corresponds to the total distance that the particle has moved, which is $c\tau$.
Substituting this into Equation \ref{equ:wormLikeChainMSD} gives the mean squared displacement of the particle as
\begin{equation}
\label{equ:wormLikeParticleMSD}
\langle\boldsymbol{x}^2(\tau)\rangle_{\mathrm{Worm}}=2P v\tau\left[1-\frac{P }{v\tau}\left(1-e^{-\frac{v\tau}{P}}\right)\right].
\end{equation}
For short time scales, characterised by $c\tau\ll P$, this is approximately given by
\begin{equation}
\label{equ:11}
\langle\boldsymbol{x}^2(\tau)\rangle_{\mathrm{Worm}}\approx v^2\tau^2 ,
\end{equation}
indicating that the motion of the particles is approximately ballistic over short time periods. On the other hand, at long time scales, characterised by $v\tau\gg P$, Eq.~\ref{equ:wormLikeParticleMSD} yields
\begin{equation}
\label{equ:12}
\langle\boldsymbol{x}^2(\tau)\rangle_{\mathrm{Worm}}\approx 2P v\tau,
\end{equation}
suggesting that the dynamics tend to Brownian motion over long time periods, with a diffusion coefficient of $D=P v/2$.


\section{A forward simulation of particles with motility and interactions}
\label{sub:forwardSimulation}

\begin{figure}[t!]
\centering
\includegraphics[width=0.9\linewidth]{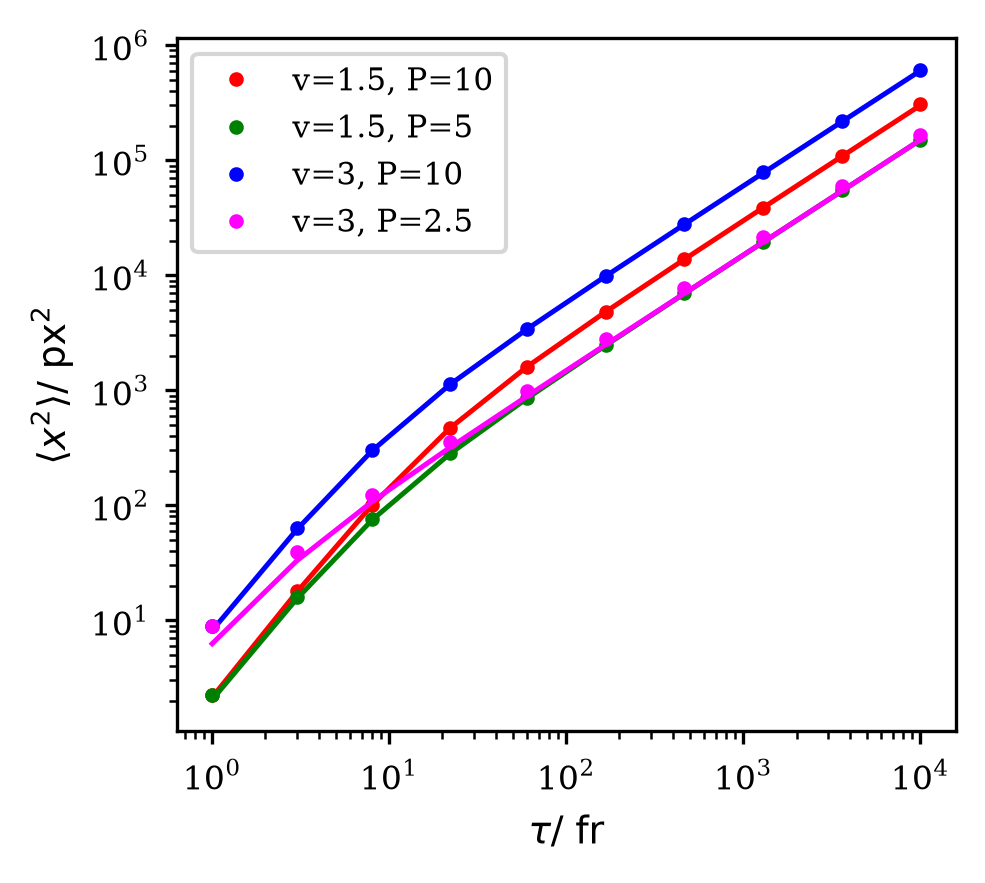}
\caption{The measured mean squared displacements of the simulated non-interacting particles ($R_i=0$) matches the worm-like mean squared displacement given in Equation \ref{equ:wormLikeParticleMSD}. The solid markers  represent MSD from DDM measurements, each point is calculated from the distance moved by $1000$ particles in $1000$ equally spaced intervals of a $37,000$ frame simulation. The speed, $v$, is in units of $\mathrm{px}\thinspace\mathrm{fr}^{-1}$ and the persistence length, $P$, is in units of $\mathrm{px}$.   The solid lines   indicate the theoretical expression (matching color, overlayed with no free parameters).  }
\label{fig:msdCheck1}
\end{figure}

A simulation algorithm was  created to generate controlled flocking behaviour, while introducing as few free parameters as possible. The selected algorithm is \ the Vicsek model~\cite{vicsekOriginal}.
%
In the simulation, each particle moves with fixed speed $v$ but variable direction. Some typical outcomes of the simulation are in shown  in Figure~\ref{fig:snapshotGroup}. The simulation area has periodic boundary conditions in order to maintain a constant particle density without introducing any walls, which would affect the dynamics. At each step, every particle aligns itself with the average momentum of itself and its neighbours, where the neighbours are defined to be all particles within the interaction radius $R_i$. An additional random rotation is then added for each particle. This rotation is normally distributed about zero, with a standard deviation that is controlled via a free input parameter. Finally, each particle moves forward by the fixed amount required to maintain a user defined speed.
%
Table~\ref{tab:simulationParameters} describes the free input parameters of the model and Figure~\ref{fig:snapshotGroup} depicts some typical behaviours of the simulated particles.   All of the code was written in Python and makes extensive use of the Python ecosystem, including NumPy, Matplotlib and the SciPy library. Figure~\ref{fig:codePipeline} provides an overview of how information flows through the code pipeline.   The code for the simulation is provided on \href{https://github.com/Finn-Dawson/continuum_ddm_and_flock_multimulti.git}{github}.


\begin{table}[b!]
\centering
\footnotesize
\newcolumntype{P}[1]{>{\centering\arraybackslash}p{#1}}
\begin{tabular}{ |p{0.3\linewidth}|P{0.15\linewidth}|p{0.2\linewidth}| p{0.1\linewidth}|}

 \hline
 \textbf{Variable name} & \textbf{Notation} &\textbf{Description} & \textbf{Range}\\
 \hline
 \hline
 \texttt{numberOfParticles} & $N$ & The number of simulated particles. & 1,000- 8,000 \\
 \hline
 \texttt{numberOfFrames} & $T_f$ & The number of simulated frames. & 1,000- 37,000 \\
 \hline
 \texttt{speed} & $v$ & The constant speed at which the particles move (px/frame). &  1.5- 4.5\\
 \hline
 \texttt{persistenceLength} & $P$ & A measure of how rapidly the particles randomly change their direction of travel without the effect of interactions. This is the standard persistence length of polymer physics (px). & 2.5-20    \\
 \hline
 \texttt{interactionRadius} & $R_i$ & The range of particle interactions (px). & 0-50\\
\hline

\end{tabular}

\caption{The simulation is controlled by 5 free parameters. The first column gives how the parameter is denoted in the code, the second gives how it is denoted in this document, the third describes the parameter, and the fourth the range explored in this study.}
\label{tab:simulationParameters}
\end{table}


\subsection{The behavior of free particles}
If the interactions are excluded from this motion (in our code, by setting the radius of influence of the particles to zero) then the dynamics yield the worm-like mean squared displacement given by Eq.~\ref{equ:wormLikeParticleMSD}. This is verified in Figure \ref{fig:msdCheck1}.

\section{DDM processing in the context of computational simulations: methods and  `tricks'}
\label{sub:DDMProcessing}

\begin{figure}[t!]
\centering
\includegraphics[width=0.6\linewidth]{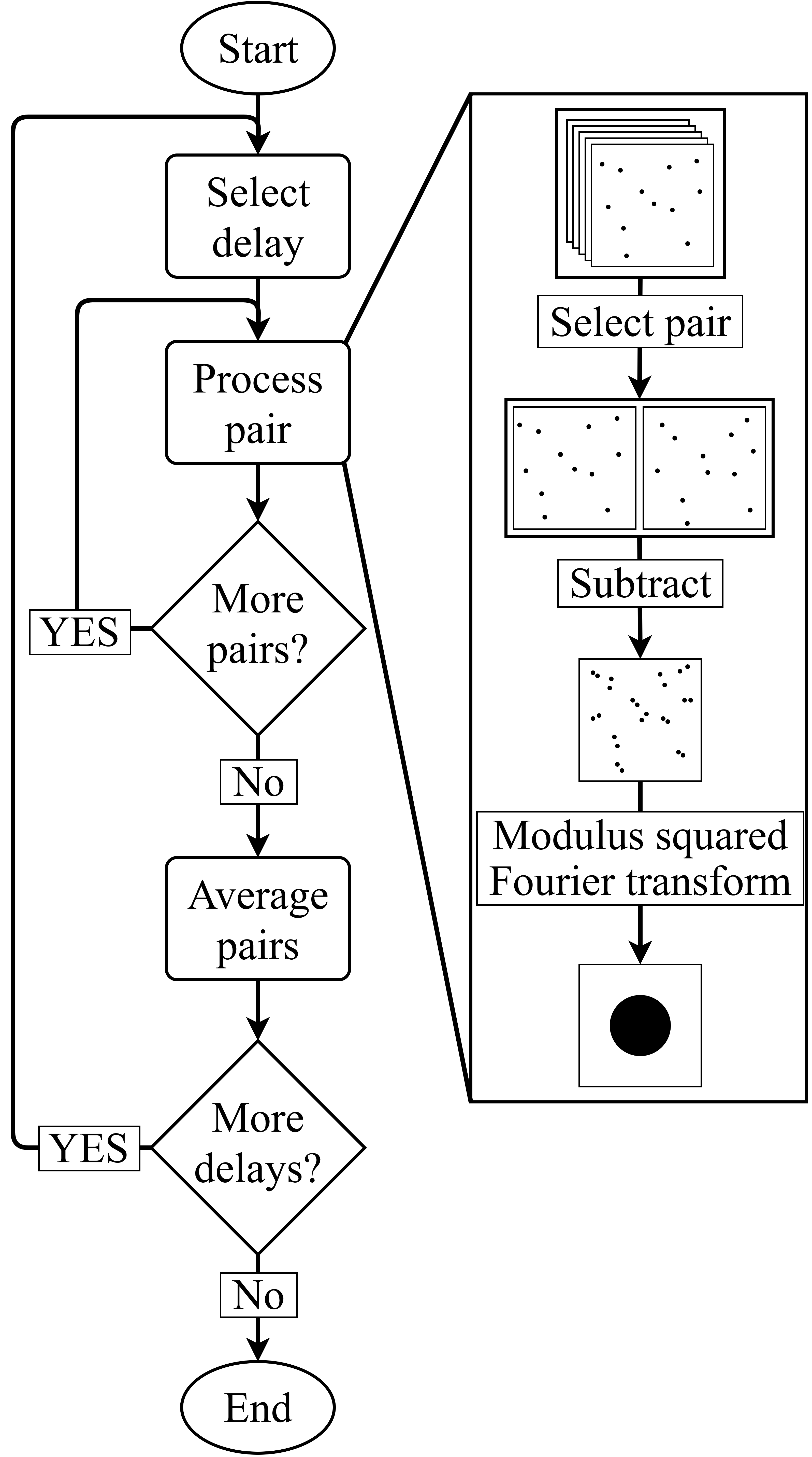}
\caption{A representation of how the DDM algorithm works.}
\label{fig:ddmProcessing}
\end{figure}

The function of the DDM algorithm is to evaluate the image structure function via Equation~\ref{equ:ISF}. This is done by selecting pairs of frames, separated by a given delay, taking the difference of each pair, then calculating the modulus squared Fourier transform for each, and averaging the results. This is performed for each delay.
Figure~\ref{fig:ddmProcessing} depicts this process and Table~\ref{tab:ddmParameters} describes the free parameters of the DDM algorithm.

\begin{table}[b!]
\centering
\footnotesize
\newcolumntype{P}[1]{>{\centering\arraybackslash}p{#1}}
\begin{tabular}{ |p{0.3\linewidth}|P{0.15\linewidth}|p{0.2\linewidth}| p{0.1\linewidth}| }

 \hline
 \textbf{Variable name} & \textbf{Notation} &\textbf{Description} & \textbf{Range}\\
 \hline
 \hline
 \texttt{waveNumber} & $q$ & The Fourier wavenumber used for DDM ($\textrm{px}^{-1}$). & 0.01- 1  \\
 \hline
 \texttt{numberOfDirections} & $K$ & The number of Fourier wave--directions used in DDM. & 1, 30\\
\hline
 \texttt{tauMax} & $\tau_{\mathrm{max}}$ & The maximum delay time used for DDM (frames). & 41   \\
 \hline

\end{tabular}

\caption{The parameters controlling the DDM analysis here. In the companion paper~\cite{flock_multi_multi} these are extended to enable a complete analysis of the system's spatiotemporal coherence.}
\label{tab:ddmParameters}
\end{table}

\subsection{Computation cost in DDM - why efficiency is key}
\label{subsub:DDM complexity}

The DDM algorithm is  computationally expensive. Consider a video of $N$ frames, each consisting of $M \times M $ pixels. A full analysis might use in principle  $\frac{N}{2}(N-1)=O(N^2)$ possible frame pairs, each of which requires a fast Fourier transform, which itself has a complexity of $O(M^2\log{M^2})$. The total complexity of transforming all the possible pairs is therefore $O(N^2M^2\log{M^2})$. A relatively short video of $1000$ frames of size $1024 \times 1024\thinspace\mathrm{px}$ would therefore take of the order of ${10}^{13}$ operations. As a result, the particular implementation of the algorithm is crucial in developing an effective DDM analysis environment.

The simplest efficiency gain, often deployed on experimental data,  is to not consider every pair of frames. Selecting a subset of delay times and a subset number of pairs for each delay can yield good enough results with far less computational cost. Another simple technique is to exploit the linearity of the Fourier transform by transforming the whole frame stack, then picking pairs and subtracting them afterwards. This is only useful if the total number of pairs to be considered is more than the number of frames in the video.

Processor time is not the only problem. Storing e.g.~$1000$ frames of uncompressed $1024 \times 1024\thinspace \mathrm{px}$ 8 bit video requires a few gigabytes of memory, so working with videos significantly longer than this will become difficult, as only a section of the video can be loaded into RAM at any time.  Working on subsections of the movie means sacrificing delay times longer than that section, which is not always desirable.

\begin{figure}[t!]
\centering
\includegraphics[width=0.9\linewidth]{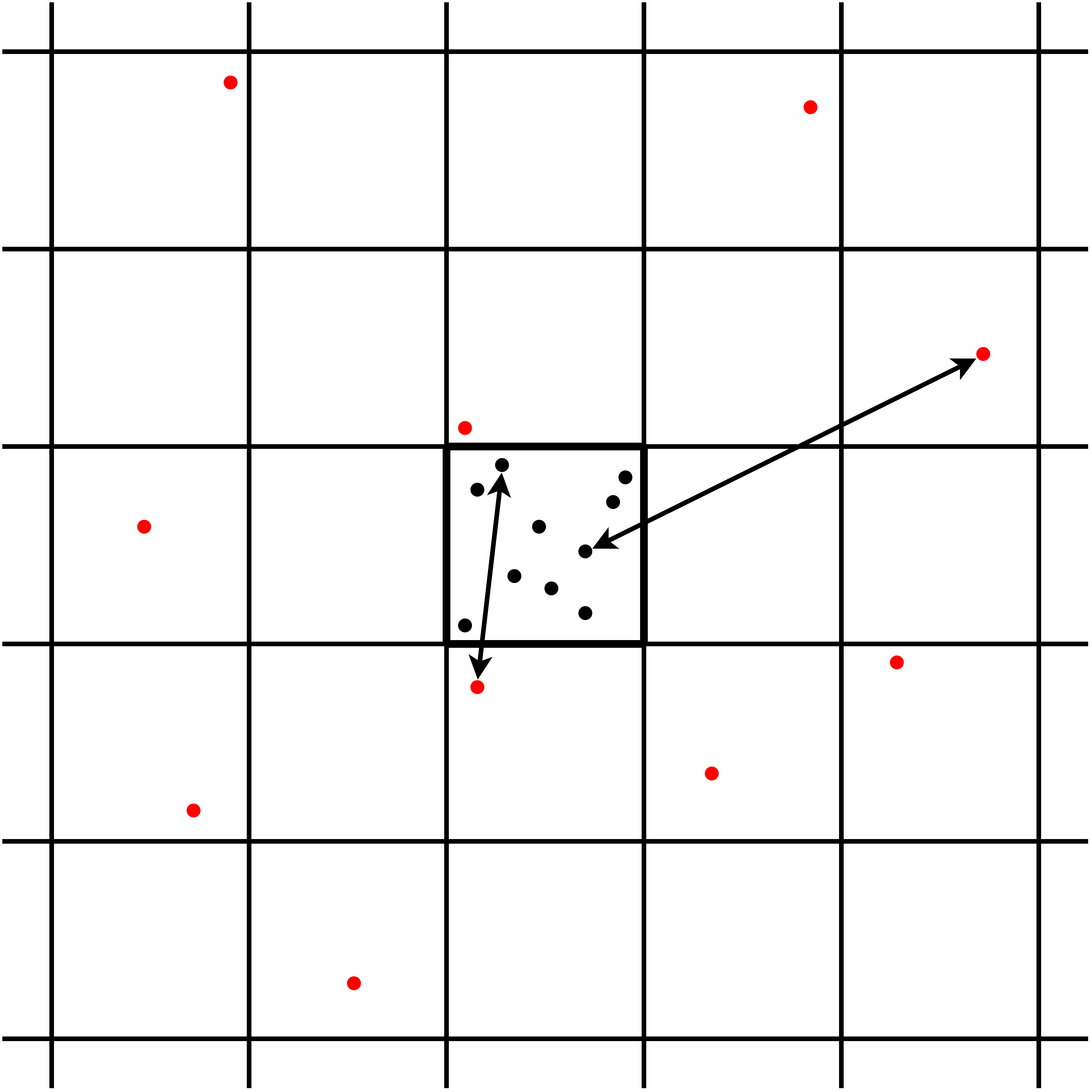}
\caption{A representation of how the continuous implementation can work with a periodic simulation. The red dots indicate the particle positions given to the DDM algorithm, whereas the black dots represent the effective positions that the simulation uses to calculate interactions. The bold square indicates the periodic region for which the interactions are calculated.}
\label{fig:periodicityTrick}
\end{figure}

\subsection{A `continuous space' implementation of DDM}
The output of the simulation detailed in Section \ref{sub:forwardSimulation} is a set of $x$-$y$ positions, one per particle per frame. In order to apply the conventional DDM algorithm, these positions would have to  be inflated into a video, which would consist of mostly blank pixels, hinting at a potential efficiency gain with an alternative approach.
As mentioned in Section~\ref{sub:DDMTheory}, the DDM processing operation of Equation~\ref{equ:ISF} is equally valid for a discrete input, such as a video, or a continuous input, such as a set of $x$-$y$ coordinates. It is therefore valid to use the density defined in Equation~\ref{equ:ParticleDensity} to directly evaluate the image structure function without creating a synthetic video at all. Since each frame is represented by far less data, this approach helps to avoid the problems described in the previous section, as less data needs to be processed and stored. As an example, $100,000$ frames of a $1000$ particle simulation can be stored as $x$-$y$ coordinates in less than $1\thinspace\mathrm{GB}$ of RAM, whereas the same frames would require $100\thinspace\mathrm{GB}$ when stored as a relatively low resolution, $512\times512\thinspace\mathrm{px}$ video.

Evaluating the DDM algorithm in this continuous way has additional advantages. Firstly, any set of wave vectors can be probed, whereas the conventional discrete Fourier transform constrains those wave vectors to be set by the fixed pixel grid. The continuous implementation therefore allows for the calculation of the image structure function at a  smaller set of output wave vectors, which can be arranged in whatever distribution is optimal for the use case. Since a radial average of the image structure function was required for this work, it was convenient to choose the wave vectors to lie on a set of concentric circles. Also, since it was necessary to probe multiple orders of magnitude of wavenumber, it was useful to choose the radii of these circles to be logarithmically spaced. {Note that units of \textrm{px} are used for length throughout this work, to maintain a connection to the mainstream DDM literature, but the continuous space implementation renders this an arbitrary assignment. i.e. we are not constrained to integer-pixel length measurements.}

\begin{figure}[t!]
\centering
\includegraphics[width=0.9\linewidth]{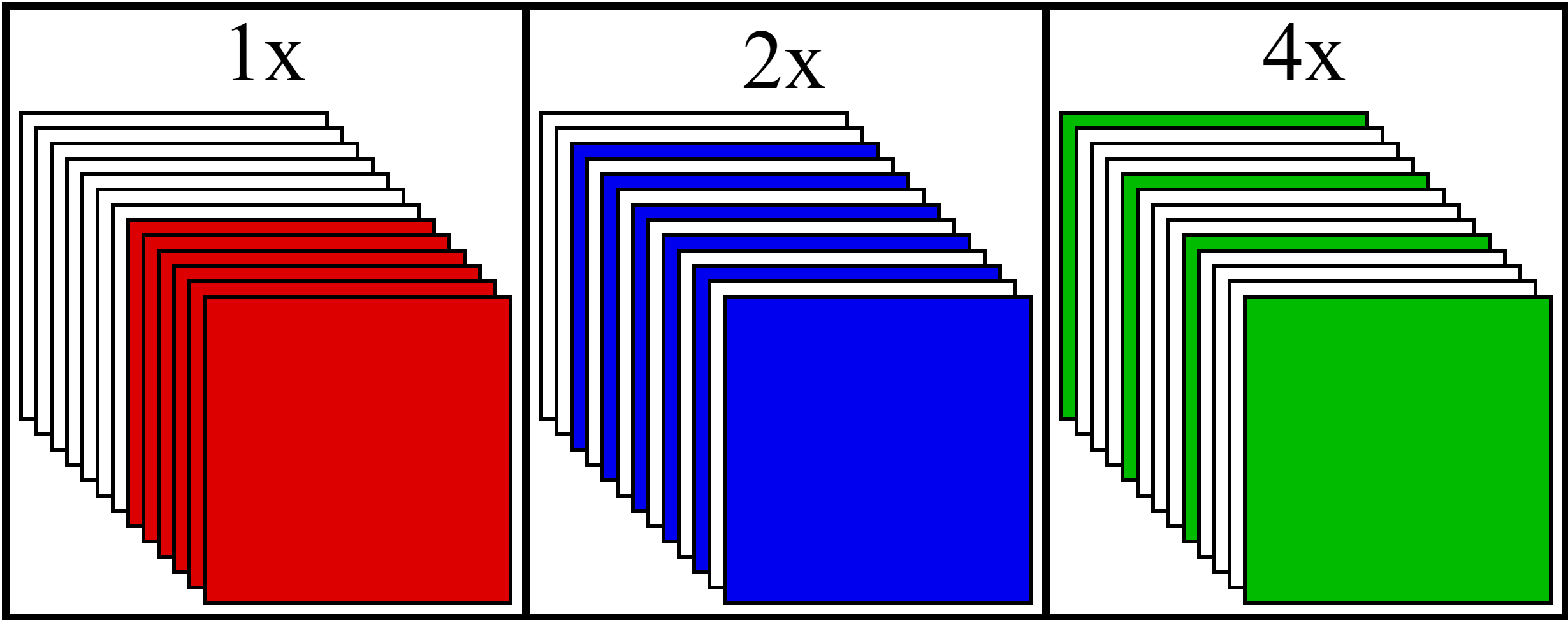}
\caption{Emulating multiple frame rates is  an efficient way to analyse a wide range of delay times using DDM. Each box represents the frames used for a different emulated frame rate.}
\label{fig:frameRateDiagram}
\end{figure}


For avoidance of doubt, it is worth noting that this continuous version of the DDM algorithm would {\it not} be useful under `normal' circumstances: If the original data is in the form of a video, the $x$-$y$ positions of each particle would first need to be extracted from the video by segmentation, which is not always possible or robust. Additionally, if the $x$-$y$ positions of the particles are obtained, there are other statistics and metrics that one would apply in place of DDM~\cite{particleTrackAnalysis}, starting e.g. from the distribution of the means square displacements.
The continuous algorithm should be viewed as a very convenient platform to test what DDM could do, without having to use as much processing time as the conventional video-based method would require.
%

A consequence of using the continuous implementation is that the periodicity of the discrete Fourier transform is lost. This periodicity is important since it allows the simulation to be run in a box with periodic boundary conditions. Without the periodicity of the discrete Fourier transform, the periodic boundary conditions result in artifacts due to particles `jumping' from one side of the box to the other, however, they are necessary in order to keep the density of particles in the simulation constant.
A solution is to allow the particles to continue to infinity in all directions, while calculating any interactions as if they were all within the original periodic box. This keeps a memory of the `real', relative positions of particles, which is crucial in the case of interacting particles, while also avoiding particles jumping large distances in a singe step. Figure~\ref{fig:periodicityTrick} communicates this concept visually.

As another consequence of moving from a video-based implementation to this continuous implementation, the length scale of the simulation and DDM analysis, defined by the pixel, becomes  arbitrary.

For a given time interval (the delay time $\tau$), two key conditions need to be met for DDM to yield high quality data. Firstly, enough pairs of frames must be considered, to average out random fluctuations in the data, and secondly, these pairs must span a long enough section of the simulation for the dynamics of the particles to be fully observed. The most efficient way to achieve this for a large range of delays is to run multiple DDM processes, each only in enough depth  to cover a small range of delays, then to combine their outputs. To do this, a long simulation is first executed and saved. Then only a short section at the beginning is considered for the short delay times, as that is sufficient to meet the two conditions mentioned above. Then, the same number of frames is selected from the saved simulation, first with  2 frames gap, then 3 frames gap,  and so on until a long enough delay time is reached. This is illustrated in Figure~\ref{fig:frameRateDiagram}

\subsection{An effective implementation with GPU acceleration}
Both the forward simulation and the DDM processing algorithms involve many simple calculations on large data sets. For example, the simulation requires the calculation of $\sim 10^6$ particle interactions per frame and the DDM processing takes into account $\sim 10^6$ frame pairs, each of which requires the `process pair' calculation depicted in Figure \ref{fig:ddmProcessing}. These kinds of calculations are highly parallelisable and are therefore prime candidates for GPU acceleration. These processes were  performed using CuPy, a CUDA accelerated, NumPy compatible Python library, which outperformed NumPy by approximately an order of magnitude in these tasks.   The DDM processing code, which utilises all of the optimisations of Section \ref{sub:DDMProcessing}, is provided on \href{https://github.com/Finn-Dawson/continuum_ddm_and_flock_multimulti.git}{github}.


\begin{figure}[t!]
\centering
\includegraphics[width=1\linewidth]{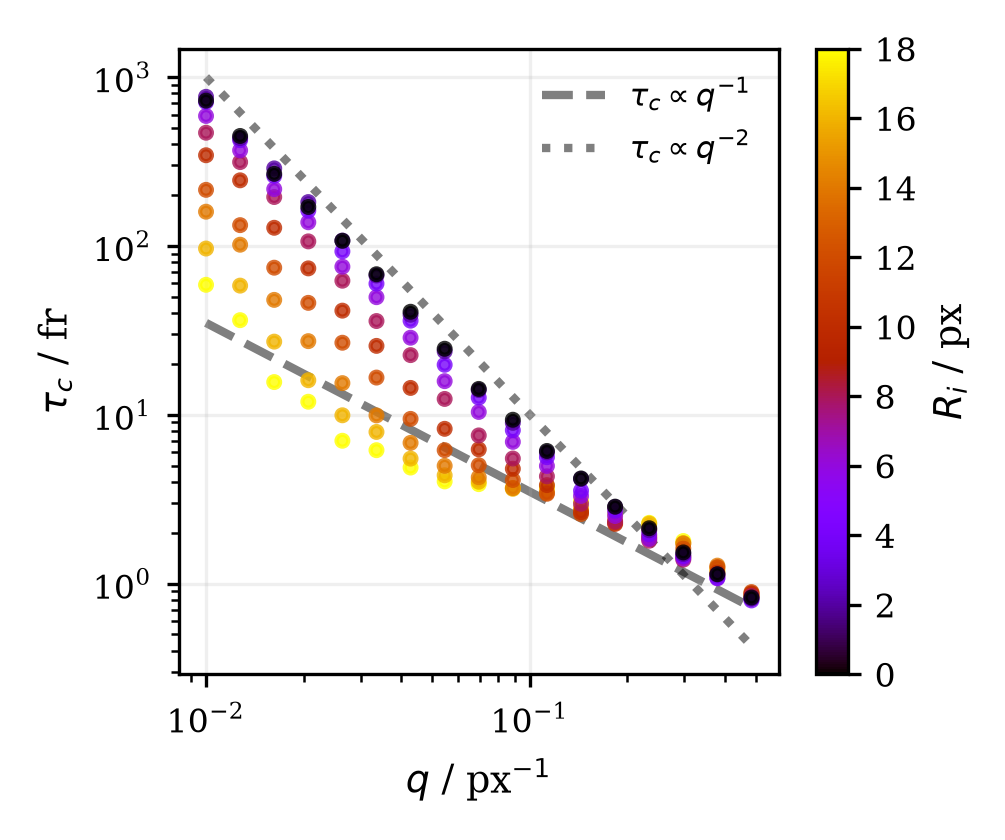}
\caption{As the radius of influence increases, the characteristic timescales of small wavenumbers reduce, indicating an increasing persistence length. The steeper black line denotes the theoretical timescales for the expected Brownian motion of non-interacting particles over long time periods, whereas the shallow line has the gradient expected for ballistic motion.  The simulations were run with an intermediate density of $4\times10^{-3}\thinspace\mathrm{px}^{-2}$. $R_i$ has units of $\mathrm{px}$.}
\label{fig:transition}
\end{figure}


\section{Results from DDM analysis of simulated persistent motility and flocks}
\label{sec:Results and Discussion}

\subsection{Qualitative results from empirical fits}
\label{sub:AnalysisOfDDMOutput}

Initially, the image structure function was fitted with the empirical exponential decay given in Equation~\ref{equ:EmpiricalFit}. At this point, $A\left(\boldsymbol{q}\right)$ and $B\left(\boldsymbol{q}\right)$ in Equation~\ref{equ:StructuretoScatter} were treated as additional fitting parameters to add flexibility to the regression. The resulting timescales were then explored for a range of simulation input parameters to search for ways in which those parameters could be recovered from the image structure function. One important test is shown in Figure~\ref{fig:transition}.

Firstly, the characteristic timescales for non-interacting particles, indicated by $R_i=0\thinspace \mathrm{px}$, confirm the Brownian and ballistic limits of the worm-like motion discussed in Section~\ref{sub:MSDtheory}. This is apparent in the inverse squared relationship for small wavenumbers and the inverse linear relationship at large wavenumbers\cite{ddmReview}, corresponding to long and short length scales respectively.

Another important feature of Figure~\ref{fig:transition} is the fact that the timescales for all interaction radii have similar forms to the timescales of the non-interacting particles. This implies that the worm-like MSD could also be a valid model for interacting particles, despite only being analytically correct for non-interacting particles. The key difference on the plot is that timescales for small wavenumbers decrease as the radii of influence increases, which is what would be expected for Brownian motion with an increasing diffusion coefficient. It was shown in Section~\ref{sub:MSDtheory} that the diffusion coefficient of the long timescale, Brownian dynamics of worm-like particles is given by $D=Pv/2$, so the persistence length of the motion is therefore seen to increase as the radius of influence increases.
Figure~\ref{fig:snapshotGroup} helps to explain the origin of this effect. As the radius of interactions increases, the particles form continually larger flocks, in which the particles move together as a group. Large flocks follow straighter paths than small flocks or individual particles because the random fluctuations of the particles' directions are averaged out within the flock. The average persistence length of the particle tracks therefore increases with flock size, which itself increases with the radius of interactions.


\subsection{Cluster size\label{sec:cluster_size}}
\begin{figure}[t!]
\centering
\includegraphics[width=0.9\linewidth]{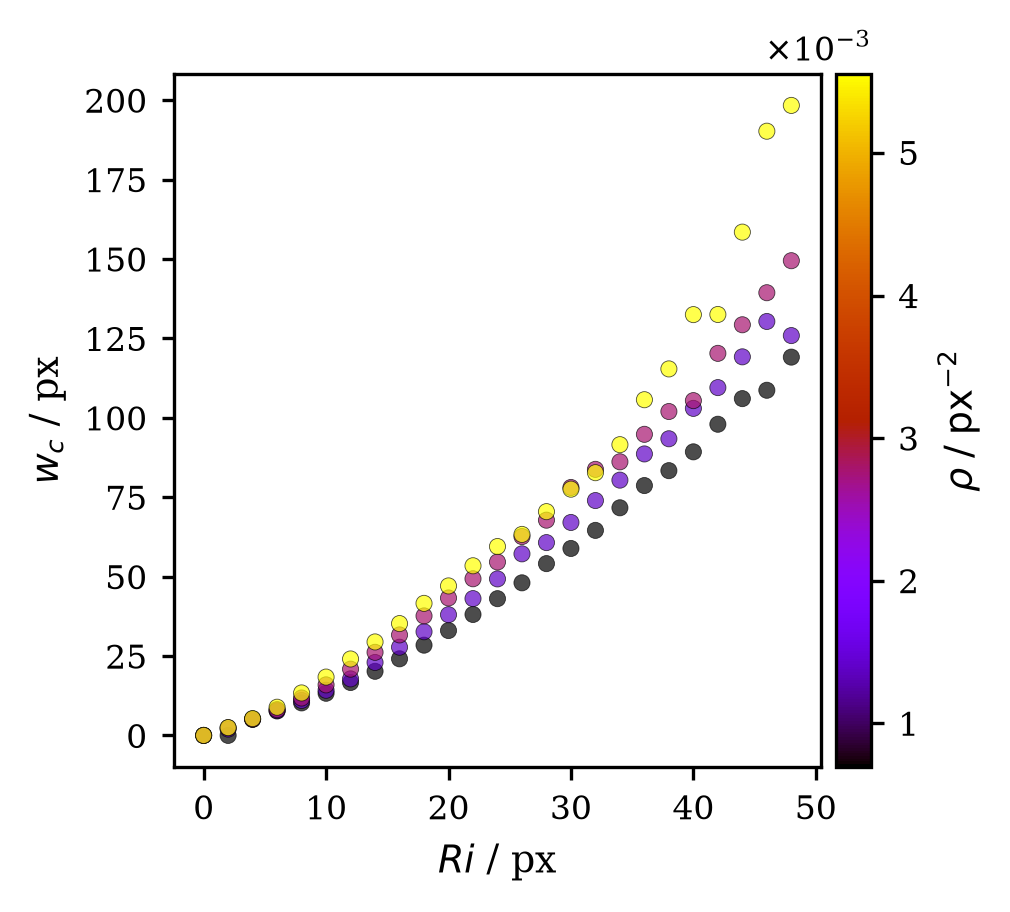}
\caption{The flock size was taken as the cluster size $w_c$ defined in the text. The density $\rho$ was controlled by varying the particle number $N$. The remaining simulation parameters were: $v=1.5\textrm{px fr}^{-1}$, $P=10\textrm{px}$, and $L=1200\textrm{px}$.}
\label{fig:flockSize}
\end{figure}

To validate the DDM approach, a reference metric that does not make use of DDM is required, and is of course possible with the knowledge of particle trajectories. An adjacency method was chosen, where particles are connected if they satisfy two criteria: they are within $R_i$ of each other, and their velocities are aligned within a tolerance. Particles then form several connected `clusters' or flocks; the diameters of which are taken to be $w_c = 2\sqrt{2}R_g$. $R_g$ is the radius of gyration, and $w_c$ is the diameter that a uniform, circular flock with radius of gyration $R_g$ would have. The mean flock size was then calculated by averaging over several frames of several simulation instances for flocks with more than two member particles.

The results of this definition of flock size are shown in Figure~\ref{fig:flockSize}. A notable feature is that increasing the density increases the flock size. In denser systems connected particle chains can grow longer, thus giving larger flocks.

In the companion paper~\cite{flock_multi_multi} we extend the continuous DDM method presented here to directly analyse flock size in Vicsek systems.

\subsection{Conclusions}

This paper has presented the methodology to carry out DDM in the context of simulations, where the particle tracks are known. It has been shown that in the class of persistent walkers, the MSD recovered from DDM matches the analytical expectation.  This is an example of using the continuum approach to validate how much information about the system can be recovered by DDM.   The method is also extended here to simulations of particles interacting over a finite range via their velocity vectors in a Vicsek model, and forming flocks.   These elements are further developed in the companion paper\cite{flock_multi_multi}, where we show that carrying out DDM systematically as a function of spatial and temporal subsets of the ``video'' allows to recover even more information, and specifically the spatio-temporal coherence of the dynamics, which in the case of flocks is the flock size and lifetime.

\subsection*{Code Availability}
The code used in this work is available on github:\url{https://github.com/Finn-Dawson/continuum_ddm_and_flock_multimulti.git}
\bibliography{references2}






\end{document}